\documentclass[11pt,a4paper]{article}
\usepackage[T1]{fontenc}
\usepackage{lmodern,microtype}
\newcommand{\papername}{Inter-Frame RVQ Search with a Calibrated Spectral Proxy for Neural Audio Codecs}
\usepackage[a4paper,margin=26.5mm,includeheadfoot,headheight=14pt,headsep=8pt,footskip=20pt]{geometry}
\usepackage{float,needspace}
\usepackage{amsmath,amssymb,booktabs,array,graphicx,xcolor,caption,tikz,fancyhdr,titlesec}
\usetikzlibrary{arrows.meta,positioning,calc}
\definecolor{ink}{HTML}{152D44}
\definecolor{slate}{HTML}{475F72}
\definecolor{tealx}{HTML}{00766C}
\definecolor{amber}{HTML}{A84F18}
\definecolor{grid}{HTML}{CFDCE3}
\definecolor{pale}{HTML}{EFF4F7}
\definecolor{sea}{HTML}{E3F4F0}
\usepackage[unicode,colorlinks=true,allcolors=tealx]{hyperref}
\hypersetup{pdfauthor={Haoran He},pdftitle={\papername}}
\renewcommand{\arraystretch}{1.12}

\fancypagestyle{first}{\fancyhf{}\fancyfoot[C]{\small\color{slate}\thepage}}
\titleformat{\section}{\Large\sffamily\bfseries\color{ink}}{\textcolor{tealx}{\thesection}}{.65em}{}
\titleformat{\subsection}{\large\sffamily\bfseries\color{ink}}{\thesubsection}{.62em}{}
\titlespacing*{\section}{0pt}{10pt}{3pt}
\titlespacing*{\subsection}{0pt}{7pt}{1pt}
\DeclareCaptionLabelSeparator{gap}{\enspace}
\newcommand{\largerthan}{>}\newcommand{\best}[1]{{\bfseries\color{tealx}#1}}
\newcommand{\lead}[1]{\textbf{\color{ink}#1}\enspace}
\newcommand{\tabhead}[2]{\captionof{table}{#1}\label{#2}}
\newcommand{\mae}{\operatorname{MAE}}
\newcommand{\native}{\mathbf{0}}
\newcommand{\code}{\mathbf{a}}

\newcommand{\bodyfont}{\fontsize{10.9}{13.7}\selectfont}
\tikzset{lab/.style={font=\sffamily\footnotesize,text=ink,align=center},flow/.style={-{Stealth[length=2mm]},semithick,slate},block/.style={lab,rounded corners=2pt,draw=slate,fill=pale,minimum height=8mm},learn/.style={block,draw=tealx,fill=sea},rev/.style={-{Stealth[length=2mm]},thick,amber}}
\newcommand{\keepsection}{\par\Needspace{6\baselineskip}}
\begin{document}
\thispagestyle{first}\bodyfont
{\raggedright\color{ink}\sffamily\bfseries\fontsize{20.7}{24.8}\selectfont
Inter-Frame RVQ Search with a Calibrated\\Spectral Proxy for Neural Audio Codecs\par}
\medskip
{\large Haoran He\par}

\smallskip{\color{tealx}\hrule height 1pt}\medskip
\begingroup\small

\lead{Abstract}After an audio encoder computes its features, residual vector quantization (RVQ) typically selects indices separately for each frame. The decoder synthesizes neighboring frames together. We study how to revise the indices of a frozen codec when the best choice at one frame depends on choices already made nearby. A small temporal network estimates the decoded log-Mel spectrum for ten candidate index tuples per frame. A small regression head uses local spectral errors and quantizer geometry to calibrate the predicted gain from each substitution. Groups of separated frames update in parallel, and the next group immediately uses the revised sequence. On 128 held-out speakers, three-stage DAC improves from 2.262 to 2.571 wideband PESQ at 2.584 kb/s. Delaying all updates to the end of each sweep yields 2.136 with the same 22 batched predictor calls. Across six codecs the paired 95\% interval for the PESQ gain over native selection lies above zero in five cases. The original decoder and fixed-width index rate are unchanged.

\par\endgroup
\section{Introduction}

Consider two adjacent frames at a vowel onset. Changing either frame's codes may restore the same missing energy. Applying both changes at once can then overshoot. Once the first change is accepted, the second frame faces a different decision. This interaction can arise even when the encoder already uses temporal context.

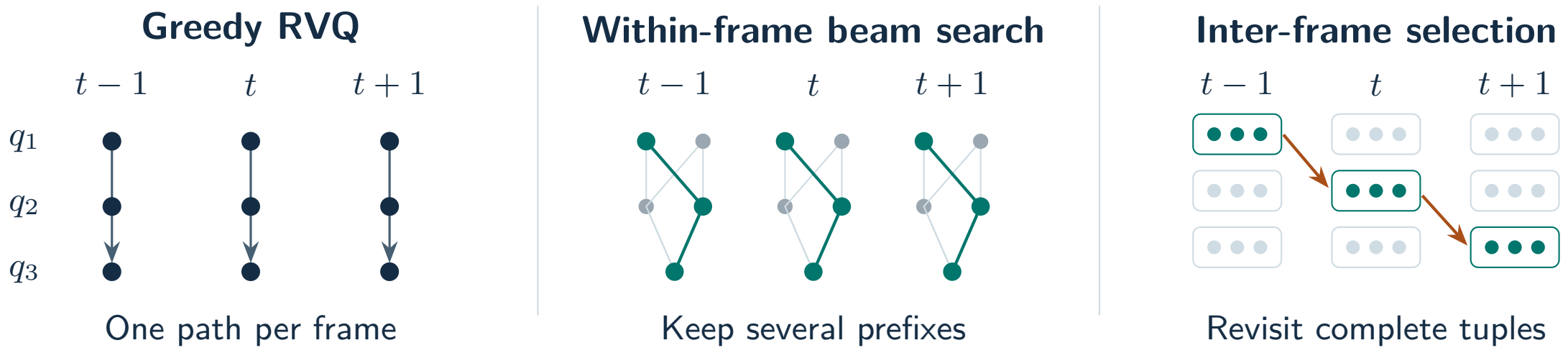
\begin{figure}[H]\centering
\begin{tikzpicture}[x=.968cm,y=1cm]
\foreach \x/\name in {0/{Greedy RVQ},5.35/{Within-frame beam search},10.7/{Inter-frame selection}}{
  \node[lab,font=\sffamily\small\bfseries] at (\x+2.45,2.83) {\name};
  \foreach \t/\a in {1/{t-1},2/{t},3/{t+1}}{
  \node[lab] at (\x+1.32*\t-.19,2.32) {$\a$};}}
\foreach \y in {1,2,3}{
\node[lab,anchor=east] at (.59,2.4-.6*\y) {$q_{\y}$};}
\foreach \t in {1,2,3}{
 \pgfmathsetmacro{\xx}{1.32*\t-.19}
 \draw[flow] (\xx,1.76)--(\xx,.68);
 \foreach \i in {1,2,3}{\fill[ink] (\xx,2.4-.6*\i) circle(2.45pt);}
 \begin{scope}[shift={(\xx+5.35,0)}]
  \foreach \i in {-.27,.27}{
   \foreach \j in {-.27,.27}{\draw[grid] (\i,1.8)--(\j,1.2)--(0,.6);}
   \foreach \y in {1.8,1.2}{\fill[slate!55] (\i,\y) circle (2pt);}}
  \draw[tealx,thick] (-.27,1.8)--(.27,1.2)--(0,.6);
  \foreach \i/\j in {-.27/1.8,.27/1.2,0/.6}{\fill[tealx] (\i,\j) circle(2.4pt);}
 \end{scope}
 \begin{scope}[shift={(\xx+10.7,0)}]
 \foreach \j in {1,2,3}{
  \ifnum\t=\j\def\col{tealx}\else\def\col{grid}\fi
  \draw[\col,rounded corners=2pt] (-.42,2.20-.52*\j) rectangle (.42,2.57-.52*\j);
  \foreach \p in {-.22,0,.22}{\fill[\col] (\p,2.385-.52*\j) circle(1.8pt);}}
 \end{scope}}
\foreach \i in {5.18,10.52}{\draw[grid] (\i,.20)--(\i,3.05);}
\draw[rev] (12.27,1.86)--(12.70,1.37);
\draw[rev] (13.59,1.30)--(14.02,.84);
\node[lab] at (2.45,.06) {One path per frame};
\node[lab] at (7.8,.06) {Keep several prefixes};
\node[lab] at (13.15,.06) {Revisit complete tuples};
\end{tikzpicture}
\par\caption{Three search patterns. Dots denote stage indices. Each outlined tuple on the right contains three indices. The right panel shows three of the ten candidate tuples per frame. Arrows indicate reuse of decisions.}\label{fig:search}\end{figure}

Predictive coding uses past quantized features to predict the next latent vector \cite{tf}. Within-frame beam search instead keeps alternative RVQ prefixes and ranks them by residual energy \cite{kim}. We keep the encoder features fixed and revisit complete tuples across time (Fig.~\ref{fig:search}). This is an analysis-by-synthesis decision \cite{celp}, with a learned approximation to synthesis during search.
 
A closely related observation holds for images. Kubaty et al.\ \cite{recap} improve frozen tokenizers by optimizing reconstruction over nearby assignments. Their RecaP objective also incorporates an autoregressive prior for predictability. We focus on three-stage speech coding at a fixed index rate. We ask how to estimate the change in reconstruction error when one tuple is replaced and how soon neighboring frames should use the revised choice. We isolate the effect of update timing by holding the scorer, candidate set and number of batched predictor calls fixed.

\lead{What changes in RVQ?}We change the path sent for each frame while keeping the original codebooks and bitstream format. At 44.1 kHz, all four methods send 645 bytes of three-stage indices for 172 DAC frames. Only the sender does extra work.

\keepsection\section{When does a neighboring choice matter?}
\subsection{Fixed candidates and a decoder objective}

For a waveform $x$, let $h_t$ be the frozen encoder output at frame $t$. A conventional RVQ stage looks up a code for the current residual and subtracts its contribution before the next stage. With a projected quantizer the lookup and subtraction can take place in different spaces. We use each codec's original codebook lookup, including projection and normalization where applicable.
 
We retain the native three-index tuple $c_{t,0}$ and create nine alternatives. At each of three stages we keep the native prefix, substitute the second, third or fourth nearest entry and greedily recompute dependent later indices. In Mimi, the first index belongs to an independent semantic branch, so changing it leaves both acoustic indices intact. The list is fixed throughout search.

Let $T$ denote the number of codec frames and $\native$ the all-native selection vector. Let $a_t\in\{0,\ldots,9\}$ select a tuple and $z(\code)$ denote the resulting quantized sequence. With log-Mel transform $M$ and original decoder $D$, the reference distortion is
\begin{equation}
 E(\code)=\mae\!\left(M(D(z(\code))),M(x)\right).
 \label{eq:ref}
\end{equation}
\subsection{Two searches with the actual decoder}

Independent search minimizes $E(\native^{t\gets k})$ separately at each frame and assembles the winners. Here $\code^{t\gets k}$ changes just one position. Starting from these winners, joint search visits every frame in chronological order and then in reverse, immediately accepting improvements in $E$. Both searches use the same candidates. Joint search adds two local refinement sweeps. Both searches use $E$ as their objective and PESQ for evaluation. Section~\ref{sec:timing} isolates update timing at a fixed number of predictor calls.

\begin{table}[H]
\tabhead{Real-decoder diagnostics. Left, PESQ-WB on 96 speakers. Right, counts of changed and clearly separated winners on development positions. Differences use unrounded means.}{tab:diag}
\centering\small
\begin{tabular*}{\linewidth}{@{\extracolsep{\fill}}lrrrrrr@{}}
\toprule
&\multicolumn{4}{c}{Search on speech clips}&\multicolumn{2}{c}{Edited neighbors}\\
\cmidrule(lr){2-5}\cmidrule(l){6-7}
Codec & Native & Indep. & Joint & Joint $-$ Indep. & Changed & Separated\\
\midrule
DAC & 2.245 & 2.442 & 2.800 & +0.357 & 232/551 & 114/551 \\
EnCodec & 1.833 & 1.897 & 2.148 & +0.251 & 156/380 & 41/380 \\
SpeechTokenizer & 1.553 & 1.701 & 1.963 & +0.263 & 198/380 & 65/380 \\
X-Codec & 2.338 & 2.461 & 2.598 & +0.137 & 169/380 & 73/380 \\
Mimi & 1.382 & 1.471 & 1.528 & +0.057 & 85/380 & 15/380 \\
MOSS & 1.687 & 1.759 & 1.905 & +0.146 & 162/380 & 17/380 \\
\bottomrule
\end{tabular*}\par\end{table}

The diagnostic set contains one clip per speaker, 32 each from LibriTTS test-clean, test-other \cite{libri} and VCTK \cite{vctk}. We used it repeatedly during development and keep it separate from the main comparison. Joint search raises mean PESQ in all six rows. For DAC, one independent scan already tests $172\times10$ substitutions. We therefore investigate a learned scoring rule.

\subsection{How the surrounding sequence changes the best tuple}

On development speech we evaluate all ten choices twice, once with native neighbors and once after modifying roughly a quarter of the sequence. We count a switch if the best tuple changes. For a stricter check we require the two winners to beat one another in their respective states by more than $0.25$ standard deviations of the codec's development gains. On DAC, 232 of 551 positions switch (42.1\%), including 114 with this larger margin. After a dense sweep changing about 85\% of frames, 395 positions switch (71.7\%), including 203 with the larger margin. These descriptive rates pool multiple positions per clip.

\lead{A change in candidate ranking.}Scaled gain is $T$ times the error reduction relative to the native tuple in the same background. On one DAC development frame, candidate 2 initially outperformed candidate 6. After dense edits, the gain of candidate 2 fell from 0.275 to 0.006, while that of candidate 6 fell from 0.212 to 0.182. Candidate 6 then ranked first.

\Needspace{11\baselineskip}\section{A lightweight network for inter-frame RVQ selection}
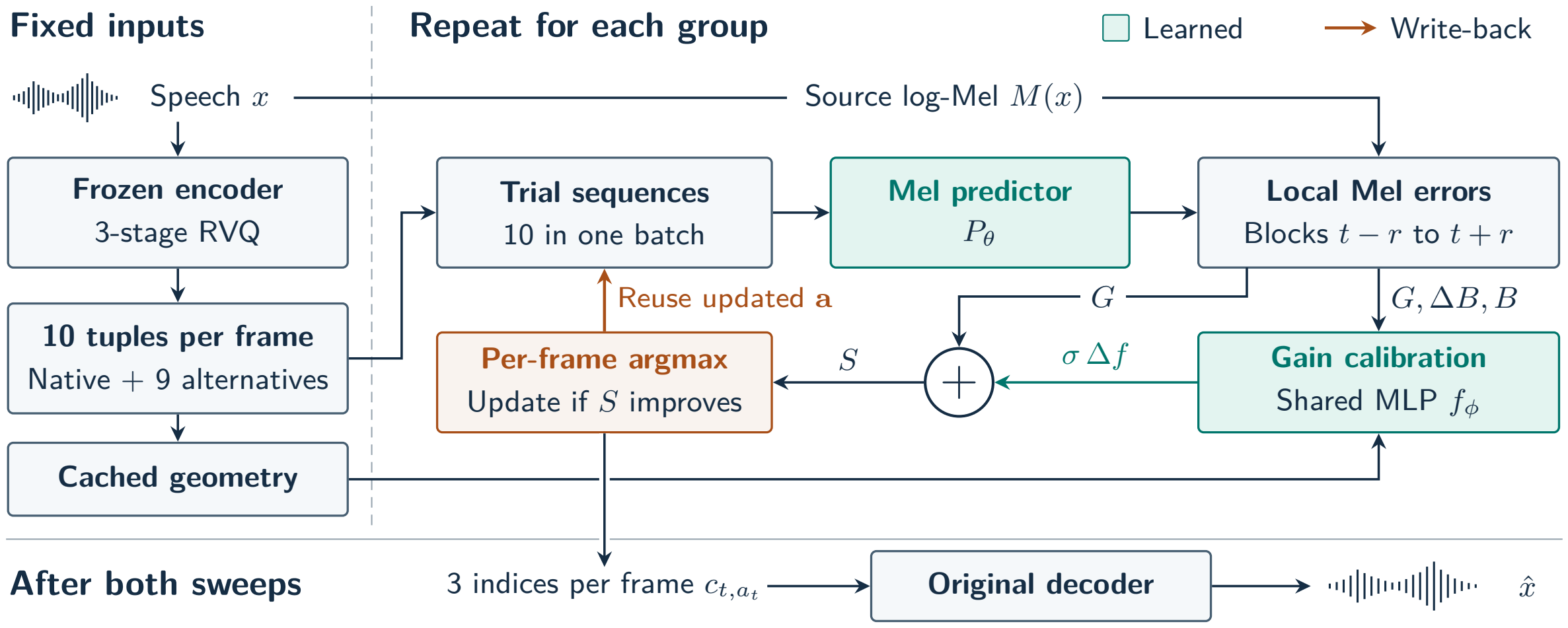
\begin{figure}[H]\centering
\begin{tikzpicture}[x=1cm,y=1cm,
 every node/.style={font=\sffamily\fontsize{8.6}{10.1}\selectfont,text=ink,inner sep=1.2pt,align=center},
 rect/.style={draw=slate,fill=pale!60,rounded corners=1.5pt,line width=.62pt,minimum height=1.10cm},
 trained/.style={rect,draw=tealx,fill=sea},
 edge/.style={-{Stealth[length=1.55mm,width=1.48mm]},ink,line width=.67pt},
 key/.style={font=\sffamily\bfseries\fontsize{10}{11}\selectfont,anchor=west},
 note/.style={font=\sffamily\fontsize{8.2}{9.2}\selectfont},
 hot/.style={edge,amber,line width=.85pt}]
\def\wave#1#2#3{\begin{scope}[shift={(#1,#2)},xscale=#3]
\foreach \a [count=\i from 0] in {.025,.04,.065,.105,.165,.13,.097,.076,.053,.035,.045,.07,.113,.138,.195,.245,.164,.117,.076,.049,.031,.018}{
 \draw[ink,line width=.58pt] (.047*\i,-\a)--(.047*\i,\a);}
\end{scope}}
\draw[slate!55,densely dashed] (3.70,1.03)--(3.70,6.23);
\draw[slate!55] (.04,.89)--(15.62,.89);
\node[key] at (.02,6.01) {Fixed inputs};
\node[key] at (4.02,6.01) {Repeat for each group};
\draw[tealx,fill=sea,rounded corners=.6pt] (11.02,5.88) rectangle (11.28,6.14);
\node[anchor=west] at (11.37,6.01) {Learned};
\draw[hot] (13.24,6.01)--(13.76,6.01);
\node[anchor=west] at (13.85,6.01) {Write-back};
\wave{.12}{5.31}{1.04}
\node (x) at (2.08,5.31) {Speech $x$};
\node[rect,minimum width=3.40cm] (enc) at (1.76,4.16) {\textbf{Frozen encoder}\\[2pt]3-stage RVQ};
\node[rect,minimum width=3.40cm] (tu) at (1.76,2.70) {\textbf{10 tuples per frame}\\[2pt]Native + 9 alternatives};
\node[rect,minimum height=.73cm,minimum width=3.40cm] (geo) at (1.76,1.49) {\textbf{Cached geometry}};
\node[rect,minimum width=3.35cm] (trial) at (6.03,4.16) {\textbf{Trial sequences}\\[2pt]10 in one batch};
\node[trained,minimum width=2.99cm] (pred) at (9.79,4.16) {\textcolor{tealx}{\textbf{Mel predictor}}\\[1.5pt]$P_\theta$};
\node[rect,minimum width=3.61cm] (err) at (13.78,4.16) {\textbf{Local Mel errors}\\[2pt]Blocks $t-r$ to $t+r$};
\node[trained,minimum width=3.61cm,minimum height=1cm] (cal) at (13.78,2.46) {\textcolor{tealx}{\textbf{Gain calibration}}\\[2pt]Shared MLP $f_\phi$};
\node[rect,draw=amber,fill=amber!7,minimum width=3.35cm,minimum height=1cm] (sel) at (6.03,2.46) {\textcolor{amber}{\textbf{Per-frame argmax}}\\[2pt]Update if $S$ improves};
\node[draw=ink,circle,minimum size=.68cm,line width=.78pt] (sum) at (9.58,2.46) {\Large $+$};
\draw[edge] (1.76,5.07)--(enc);
\draw[edge] (2.92,5.31)--node[pos=.60,fill=white,inner xsep=5pt]{Source log-Mel $M(x)$} (13.78,5.31)--(err);
\draw[edge] (enc)--(tu);\draw[edge] (tu)--(geo);
\draw[edge] (tu.east)--(4,2.70)|-(trial.west);
\draw[edge] (trial)--(pred);\draw[edge] (pred)--(err);
\draw[edge] (12.46,3.61)--(12.46,3.32)--node[fill=white,inner xsep=3pt]{$G$} (9.58,3.32)--(sum.north);
\draw[edge] (err)--node[right=2pt]{$G,\Delta B,B$}(cal);
\draw[edge,tealx] (cal)--node[above=2pt,text=tealx]{$\sigma\,\Delta f$}(sum);
\draw[edge] (sum)--node[above=2pt]{$S$}(sel);
\draw[hot] (sel)--node[right=2pt,text=amber,note]{Reuse updated $\code$} (trial);
\draw[edge] (geo.east)--(13.78,1.49)--(cal.south);
\node[key] at (.02,.42) {After both sweeps};
\node (ids) at (6.03,.42) {3 indices per frame $c_{t,a_t}$};
\draw[edge,preaction={draw=white,line width=3pt}] (sel.south)--(ids.north);
\node[rect,minimum height=.70cm,minimum width=3.40cm] (dec) at (10.40,.42) {\textbf{Original decoder}};
\draw[edge] (ids)--(dec);\draw[edge] (dec.east)--(13.1,.42);
\wave{13.29}{.42}{1.48}\node at (15.27,.42){$\hat x$};
\end{tikzpicture}
\par\caption{Predicted spectra give the gain $G$ and error features. The calibration head adds a correction $\sigma\Delta f$. Each group reuses the updated choices.}\label{fig:pipeline}\end{figure}
\subsection{Predicting local changes in reconstruction}

The predictor $P_\theta$ maps selected quantized vectors to log-Mel blocks. We standardize its inputs, project to 192 channels and use three residual blocks, each with layer normalization, a width-three temporal convolution, SiLU and a linear map. A two-layer output head produces $m$ values per codec frame. DAC uses dilations $(1,2,2)$, hence radius $r=5$. The other models use $(1,1,1)$ and $r=3$. Mimi and MOSS predict eight consecutive 80-band spectra per block. The others predict two.

Let $M_j$ be the source block aligned to codec frame $j$ and $\mathcal W_t=\{j:1\le j\le T,\ \lvert j-t\rvert\le r\}$. Define the error vector and the proxy gain for candidate $k$ under the current choices $\code$ by
\begin{align}
 d_{j,k}&=\left| P_\theta(z(\code^{t\gets k}))_j-M_j\right|,\\
 G_{t,k}&=\sum_{j\in\mathcal W_t}\frac{\|d_{j,0}\|_1-\|d_{j,k}\|_1}{m}.
 \label{eq:gain}
\end{align}
Candidate zero always means the native tuple at $t$. All other positions keep their latest choices. A positive gain predicts lower local error than the native tuple under the same neighboring choices. The decision to write back compares against the current choice $a_t$. The uncalibrated method scores candidates directly with $G$.
\subsection{Calibrating the gain}

The scalar gain $G$ aggregates errors across time and frequency, masking where individual errors increase or decrease. We split the $m$ entries of each $d_{j,k}$ into ten equal contiguous groups and average within each group to get $B_{j,k}$. For DAC these correspond to five ranges in each of two Mel frames. We concatenate $G_{t,k}$, all $B_{j,0}-B_{j,k}$ in the window (zero outside the clip) and $B_{t,k}$. This gives 121 dynamic features on DAC. We append the candidate vector, its displacement from the native vector, the displacement norm and stage-level geometry (Appendix~\ref{app:details}).

A shared multilayer perceptron $f_\phi$ with hidden widths 96 and 48 maps these features $X_{t,k}$ to a scalar. Let $\sigma$ denote the standard deviation of the training gains. The calibrated score is
\begin{equation}
 S_{t,k}=G_{t,k}+\sigma\big[f_\phi(X_{t,k})-f_\phi(X_{t,0})\big].
 \label{eq:cal}
\end{equation}
Subtracting the native correction fixes $S_{t,0}=0$. The geometry can be cached. The spectral inputs and hence the correction are recomputed as neighbors change.

In Fig.~\ref{fig:pipeline}, $\Delta f$ is the difference between the two head outputs in Eq.~\eqref{eq:cal}. Temporal information reaches it through the error blocks, without a second temporal pass.

\subsection{Learning from actual substitutions}

For each codec, we first fit the predictor to spectra from the frozen decoder for native sequences and randomly perturbed copies. We then freeze the predictor. For each sampled position we decode all ten choices under each training background and set

\begin{equation}
 Y_{t,k}=T\left[E(\code^{t\gets0})-E(\code^{t\gets k})\right],\qquad
 e_k=(S_{t,k}-Y_{t,k})/\sigma .
\end{equation}
Multiplication by $T$ puts the mean error change on the scale of a sum over blocks. With $\bar e$ the mean over ten candidates, we minimize
\begin{equation}
\mathcal L_\mathrm{cal}=\frac{1}{9}\sum_{k=1}^9 \rho(e_k)
 +\frac{0.5}{10}\sum_{k=0}^9\rho(e_k-\bar e),
\end{equation}
where $\rho$ is smooth L1 with transition at 0.6. Centering emphasizes relative gaps. We use native and partially edited neighbors for all codecs and add a densely edited background for DAC. The target uses the whole decoded clip, while the predictor observes only local consequences.
\subsection{Grouped updates with immediate feedback}
\begin{figure}[H]\centering
\begin{tikzpicture}[x=.84cm,y=.68cm]
\foreach \j in {1,...,15}{\node[lab] at (\j,2.72){\j};}
\foreach \u/\x/\y in {2/4/11,0/5/12}{
\foreach \i in {1,...,15}{
\draw[grid,fill=pale] (\i-.42,\u-.36)rectangle(\i+.42,\u+.36);}
\foreach \i in {\x,\y}{
\draw[tealx,fill=sea,thick] (\i-.42,\u-.36)rectangle(\i+.42,\u+.36);
\node[lab] at (\i,\u) {$k$};
\draw[tealx,thick] (\i-3.43,\u-.52)--++(0,-.15)-|(\i+3.43,\u-.52);}
}
\foreach \x in {4,11}{
\draw[amber,fill=amber!10] (\x-.42,-.36)rectangle(\x+.42,.36);
\node[lab,text=amber] at (\x,0) {$a^*$};
\draw[rev] (\x,1.26)--(\x,.43);}
\node[lab,anchor=east] at (.45,2) {Group $i$};
\node[lab,anchor=east] at (.45,0) {Group $i+1$};
\node[lab] at (7.5,-1.15) {Brackets mark affected output blocks. Each position chooses its own winner.};
\end{tikzpicture}
\par\caption{Two successive groups for $r=3$. Positions 4 and 11 affect disjoint sets of predictor outputs. Positions 5 and 12 use the updated choices. DAC uses $r=5$, giving 11 groups per sweep.}\label{fig:groups}\end{figure}
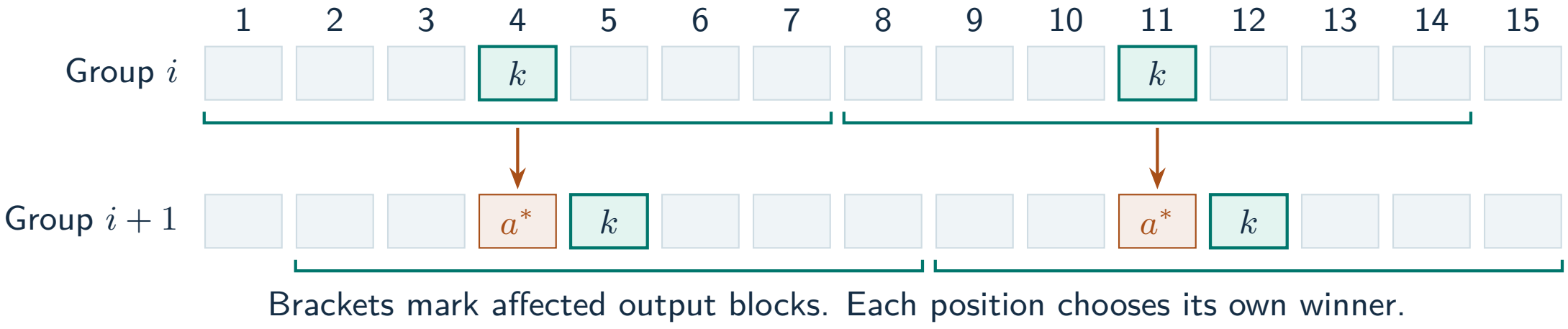

Set $w=2r+1$. Two frames spaced $w$ apart cannot affect the same proxy output. For each active group we build ten sequences. In sequence $k$, every active frame takes its own tuple $k$. Each window therefore gives the same score as an isolated substitution, even though the network evaluates many positions together. Group members can pick different winners. The actual decoder can have longer dependencies, and calibration does not guarantee descent of a global objective.

\par\noindent\begin{minipage}{\linewidth}\small
\medskip\hrule\smallskip
\lead{Algorithm 1 \quad Encoding a sequence of $T$ frames}\\
1.\quad Initialize $a_t=0$ and cache all tuples and geometry.\\
2.\quad For $i$ in $(0,\ldots,w-1,w-1,\ldots,0)$, set $I=\{t:(t-1)\bmod w=i\}$.\\
3.\qquad\quad Batch the ten substitutions for $I$ and evaluate Eq.~\eqref{eq:cal} using current $\code$.\\
4.\qquad\quad For each $t\in I$, compute $k^*=\arg\max_k S_{t,k}$.\\
5.\qquad\quad If $S_{t,k^*}-S_{t,a_t}\largerthan 10^{-6}$, set $a_t\gets k^*$. Otherwise retain $a_t$.\\
6.\quad Emit $c_{t,a_t}$ for all frames. The bitstream contains only the selected RVQ indices.\par
\smallskip\hrule\end{minipage}\par
\section{Experimental setup}

We use DAC \cite{dac}, EnCodec \cite{enc}, SpeechTokenizer \cite{st}, X-Codec \cite{xc}, Mimi \cite{mimi} and MOSS-Audio-Tokenizer \cite{moss}. We train on 3,072 LibriTTS clips from 768 speakers and validate on 76 clips from 38 other speakers. The main set uses one centered excerpt of about two seconds from each of 128 further speakers in train-other-500. All six codecs use the same recordings. Evaluation speakers are disjoint from our training and development sets. Overlap with codec pretraining data is unknown.

We used this 128-speaker set to compare model variants. After the first four-codec evaluation, we retained the frozen predictor with regression calibration, extended the comparison to SpeechTokenizer and X-Codec, and added the beam baseline and LSD on this set, and ran the DAC controls in Tables~\ref{tab:when} and~\ref{tab:ab}. We therefore treat the intervals as exploratory. For each learned selector, we encoded and decoded each clip separately with predictors trained using seeds 105--107 and corresponding heads where applicable. We averaged the three scores per speaker before averaging across speakers.

The beam baseline adapts within-frame search \cite{kim}. We expand 16 neighbors per prefix using each codec's lookup metric, then retain eight paths by squared residual norm after stage subtraction. Mimi keeps its native semantic index and searches the acoustic branch. Beam and our ten-tuple search have different candidate pools. Proxy and calibrated search share candidates, initialization and both sweeps.
\subsection{Evaluation protocol}
We pack the selected indices at fixed width, read them back and decode with the original model. We report log-Mel MAE, wideband PESQ, two intelligibility measures (STOI and ESTOI), log-spectral distance (LSD) and SI-SDR. Training and search use spectral errors. We compute PESQ only after decoding. Appendix~\ref{app:details} specifies the two spectral time grids and the resampling procedure.

The beam baseline tests within-frame search. Comparing Proxy with Calibrated measures the added value of the correction head. Section~\ref{sec:timing} keeps the scorer fixed and varies the write-back schedule at matched sweep counts.

\Needspace{18\baselineskip}\section{Results on the 128-speaker evaluation set}
\begin{table}[H]
\tabhead{Reconstruction after decoding the transmitted indices. Bold marks the best unrounded mean within each codec. Mel is log-Mel MAE. LSD and SI-SDR are in dB. Differences use unrounded means.}{tab:main}
\centering\small\setlength{\tabcolsep}{2.6pt}\renewcommand{\arraystretch}{1.06}
\begin{tabular*}{\linewidth}{@{\extracolsep{\fill}}llrrrrrr@{}}
\toprule
Codec&Selector& PESQ $\uparrow$& STOI $\uparrow$& ESTOI $\uparrow$& Mel $\downarrow$& LSD $\downarrow$& SI-SDR $\uparrow$\\
\midrule
DAC & Native & 2.262 & 0.9016 & 0.8137 & 0.14873 & 7.740 & 4.23 \\
{\color{slate}\footnotesize 2.584 kb/s} & Beam & 2.259 & 0.8994 & 0.8140 & 0.15034 & 7.883 & 3.79 \\
 & Proxy & 2.538 & 0.9218 & 0.8477 & 0.13286 & 7.539 & 4.24 \\
 & Calibrated & \best{2.571} & \best{0.9222} & \best{0.8484} & \best{0.13218} & \best{7.533} & \best{4.39} \\
\midrule
EnCodec & Native & 1.801 & 0.8779 & 0.7778 & 0.18527 & 8.310 & 0.29 \\
{\color{slate}\footnotesize 2.25 kb/s} & Beam & 1.871 & 0.8849 & 0.7877 & 0.17995 & 8.223 & \best{0.73} \\
 & Proxy & 1.937 & 0.8893 & 0.7975 & 0.17013 & 8.098 & 0.05 \\
 & Calibrated & \best{1.954} & \best{0.8917} & \best{0.8016} & \best{0.16853} & \best{8.077} & 0.36 \\
\midrule
SpeechTokenizer & Native & 1.488 & 0.8278 & 0.6938 & 0.22007 & 8.471 & -5.38 \\
{\color{slate}\footnotesize 1.5 kb/s} & Beam & 1.494 & 0.8288 & 0.6948 & 0.22160 & 8.508 & -5.08 \\
 & Proxy & \best{1.767} & \best{0.8670} & 0.7485 & \best{0.18345} & \best{8.062} & -4.92 \\
 & Calibrated & 1.764 & 0.8668 & \best{0.7489} & 0.18358 & 8.064 & \best{-4.82} \\
\midrule
X-Codec & Native & 2.314 & 0.9109 & 0.8207 & 0.16326 & 7.402 & -11.05 \\
{\color{slate}\footnotesize 1.5 kb/s} & Beam & 2.333 & 0.9122 & 0.8236 & 0.16132 & 7.374 & \best{-10.48} \\
 & Proxy & \best{2.429} & 0.9165 & 0.8304 & 0.14864 & 7.257 & -11.01 \\
 & Calibrated & 2.426 & \best{0.9170} & \best{0.8314} & \best{0.14857} & \best{7.252} & -10.87 \\
\midrule
Mimi & Native & 1.405 & 0.8123 & 0.6563 & 0.24105 & 9.735 & -12.22 \\
{\color{slate}\footnotesize 0.4125 kb/s} & Beam & 1.423 & 0.8154 & 0.6625 & 0.23932 & 9.703 & \best{-11.29} \\
 & Proxy & 1.440 & 0.8180 & 0.6651 & 0.22395 & 9.387 & -13.29 \\
 & Calibrated & \best{1.441} & \best{0.8199} & \best{0.6682} & \best{0.22238} & \best{9.345} & -12.23 \\
\midrule
MOSS & Native & 1.651 & 0.8492 & 0.7222 & 0.19555 & 8.311 & \best{-3.65} \\
{\color{slate}\footnotesize 0.375 kb/s} & Beam & 1.602 & 0.8460 & 0.7184 & 0.20181 & 8.431 & -4.02 \\
 & Proxy & 1.534 & 0.8362 & 0.6987 & 0.20615 & 8.466 & -6.09 \\
 & Calibrated & \best{1.660} & \best{0.8525} & \best{0.7247} & \best{0.19306} & \best{8.306} & -4.01 \\
\bottomrule
\end{tabular*}\par\end{table}
\begin{figure}[H]\centering
\begin{tikzpicture}[font=\sffamily\footnotesize]
\begin{scope}[xshift=0.0cm]
\node[font=\sffamily\bfseries\small] at (1.92,2.9) {vs. Native};
\draw[slate] (0.45,.02)--(0.45,2.62); \node[below] at (0.45,0) {0.0};
\draw[grid] (1.35,.02)--(1.35,2.62); \node[below] at (1.35,0) {0.1};
\draw[grid] (2.25,.02)--(2.25,2.62); \node[below] at (2.25,0) {0.2};
\draw[grid] (3.15,.02)--(3.15,2.62); \node[below] at (3.15,0) {0.3};
\node[anchor=east] at (-.08,2.39) {DAC};
\draw[tealx,line width=1.2pt] (2.8924260769737873,2.39)--(3.560044229845516,2.39);\draw[draw=tealx,line width=.9pt,fill=tealx] (3.2281506646424534,2.39) circle (2.15pt);
\node[anchor=east] at (-.08,1.9700000000000002) {EnCodec};
\draw[tealx,line width=1.2pt] (1.6253319409210227,1.9700000000000002)--(2.002177109336481,1.9700000000000002);\draw[draw=tealx,line width=.9pt,fill=tealx] (1.82069542799145,1.9700000000000002) circle (2.15pt);
\node[anchor=east] at (-.08,1.5500000000000003) {SpeechTokenizer};
\draw[tealx,line width=1.2pt] (2.706600213842466,1.5500000000000003)--(3.17203440517187,1.5500000000000003);\draw[draw=tealx,line width=.9pt,fill=tealx] (2.9349546672776343,1.5500000000000003) circle (2.15pt);
\node[anchor=east] at (-.08,1.1300000000000001) {X-Codec};
\draw[tealx,line width=1.2pt] (1.2207285128301013,1.1300000000000001)--(1.6850353486603125,1.1300000000000001);\draw[draw=tealx,line width=.9pt,fill=tealx] (1.4557430947199463,1.1300000000000001) circle (2.15pt);
\node[anchor=east] at (-.08,0.7100000000000002) {Mimi};
\draw[tealx,line width=1.2pt] (0.6239560512593016,0.7100000000000002)--(0.9309460317017513,0.7100000000000002);\draw[draw=tealx,line width=.9pt,fill=tealx] (0.7787095371633768,0.7100000000000002) circle (2.15pt);
\node[anchor=east] at (-.08,0.29000000000000004) {MOSS};
\draw[amber,line width=1.2pt] (0.2776909555541353,0.29000000000000004)--(0.8002595716388895,0.29000000000000004);\draw[draw=amber,line width=.9pt,fill=white] (0.5362238612025977,0.29000000000000004) circle (2.15pt);
\end{scope}
\begin{scope}[xshift=4.27cm]
\node[font=\sffamily\bfseries\small] at (1.92,2.9) {vs. Beam};
\draw[slate] (0.45,.02)--(0.45,2.62); \node[below] at (0.45,0) {0.0};
\draw[grid] (1.35,.02)--(1.35,2.62); \node[below] at (1.35,0) {0.1};
\draw[grid] (2.25,.02)--(2.25,2.62); \node[below] at (2.25,0) {0.2};
\draw[grid] (3.15,.02)--(3.15,2.62); \node[below] at (3.15,0) {0.3};
\draw[tealx,line width=1.2pt] (2.830901695881039,2.39)--(3.668480284209363,2.39);\draw[draw=tealx,line width=.9pt,fill=tealx] (3.2533824060112235,2.39) circle (2.15pt);
\draw[tealx,line width=1.2pt] (1.0161614622920752,1.9700000000000002)--(1.3664122649235653,1.9700000000000002);\draw[draw=tealx,line width=.9pt,fill=tealx] (1.1932620311155917,1.9700000000000002) circle (2.15pt);
\draw[tealx,line width=1.2pt] (2.641403972287662,1.5500000000000003)--(3.1259762727655476,1.5500000000000003);\draw[draw=tealx,line width=.9pt,fill=tealx] (2.880490334518254,1.5500000000000003) circle (2.15pt);
\draw[tealx,line width=1.2pt] (1.0651177610037852,1.1300000000000001)--(1.5098379376810045,1.1300000000000001);\draw[draw=tealx,line width=.9pt,fill=tealx] (1.288330621831119,1.1300000000000001) circle (2.15pt);
\draw[tealx,line width=1.2pt] (0.4624859342817218,0.7100000000000002)--(0.76908137393184,0.7100000000000002);\draw[draw=tealx,line width=.9pt,fill=tealx] (0.616422807611525,0.7100000000000002) circle (2.15pt);
\draw[tealx,line width=1.2pt] (0.6896640432765709,0.29000000000000004)--(1.260455702897161,0.29000000000000004);\draw[draw=tealx,line width=.9pt,fill=tealx] (0.9764749098569155,0.29000000000000004) circle (2.15pt);
\end{scope}
\begin{scope}[xshift=8.54cm]
\node[font=\sffamily\bfseries\small] at (1.92,2.9) {vs. Proxy};
\draw[slate] (0.45,.02)--(0.45,2.62); \node[below] at (0.45,0) {0.0};
\draw[grid] (1.35,.02)--(1.35,2.62); \node[below] at (1.35,0) {0.1};
\draw[grid] (2.25,.02)--(2.25,2.62); \node[below] at (2.25,0) {0.2};
\draw[grid] (3.15,.02)--(3.15,2.62); \node[below] at (3.15,0) {0.3};
\draw[tealx,line width=1.2pt] (0.5705974528798833,2.39)--(0.9255915166111665,2.39);\draw[draw=tealx,line width=.9pt,fill=tealx] (0.7473831659182907,2.39) circle (2.15pt);
\draw[tealx,line width=1.2pt] (0.4843228767625989,1.9700000000000002)--(0.7025837335735557,1.9700000000000002);\draw[draw=tealx,line width=.9pt,fill=tealx] (0.5958381442353129,1.9700000000000002) circle (2.15pt);
\draw[amber,line width=1.2pt] (0.32946917794179165,1.5500000000000003)--(0.5187276959186418,1.5500000000000003);\draw[draw=amber,line width=.9pt,fill=white] (0.42473907005041833,1.5500000000000003) circle (2.15pt);
\draw[amber,line width=1.2pt] (0.3284114648122341,1.1300000000000001)--(0.5178316667675973,1.1300000000000001);\draw[draw=amber,line width=.9pt,fill=white] (0.4236633058637381,1.1300000000000001) circle (2.15pt);
\draw[amber,line width=1.2pt] (0.391688796132803,0.7100000000000002)--(0.5336333217797803,0.7100000000000002);\draw[draw=amber,line width=.9pt,fill=white] (0.46397279463708413,0.7100000000000002) circle (2.15pt);
\draw[tealx,line width=1.2pt] (1.3533153124619273,0.29000000000000004)--(1.82589291986078,0.29000000000000004);\draw[draw=tealx,line width=.9pt,fill=tealx] (1.5875151677057149,0.29000000000000004) circle (2.15pt);
\end{scope}\end{tikzpicture}
\par\caption{Calibrated minus reference, PESQ-WB. Dots are means and lines are paired 95\% bootstrap intervals. Rows follow Table~\ref{tab:main}. Open circles mark intervals that include zero.}\label{fig:intervals}\end{figure}
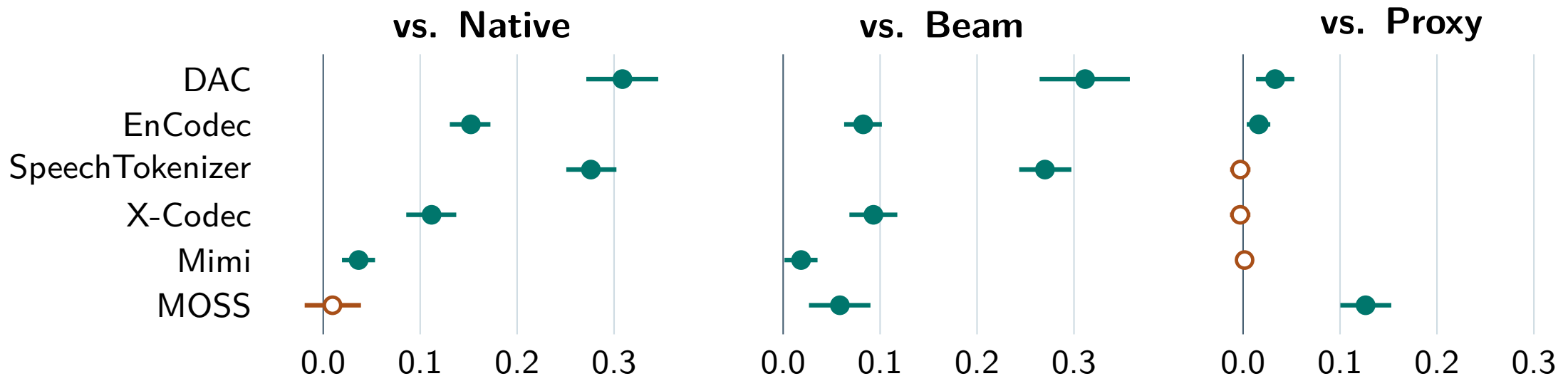

Calibrated search improves mean PESQ over native selection by 0.309 on DAC, 0.276 on SpeechTokenizer and 0.152 on EnCodec. All six means exceed the beam baseline. Adding the full calibration head to the proxy increases DAC PESQ by 0.033 [0.013, 0.053]. On MOSS, calibration recovers 0.126 PESQ, yet the difference from native is only 0.010 [$-0.019$, $0.039$]. On SpeechTokenizer and X-Codec the proxy alone scores slightly higher. Both intervals include zero. Spectral improvements need not yield better waveform fidelity, as illustrated by MOSS.

\keepsection\subsection{Effect of update timing}\label{sec:timing}
We keep the trained DAC scorer and all ten candidates fixed. Independent selection evaluates all frames against native neighbors. Synchronous selection repeats this procedure using the first pass as a fixed background. The grouped variants write back after each group. Each pass uses 11 batches of ten sequences. We count a frame as edited if its final tuple differs from the native tuple.
\begin{table}[H]\small
\tabhead{DAC with the same calibrated scorer. Batches count predictor calls, each evaluating ten sequences.}{tab:when}
\centering
\begin{tabular*}{.96\linewidth}{@{\extracolsep{\fill}}lrrrr@{}}
\toprule
Schedule & Batches & PESQ $\uparrow$ & Mel $\downarrow$ & Edited\\
\midrule
Independent & 11 & 2.287 & 0.14484 & 91.3\% \\
Synchronous & 22 & 2.136 & 0.15686 & 83.4\% \\
Grouped, one pass & 11 & 2.518 & 0.13367 & 83.4\% \\
Grouped, two passes & 22 & 2.571 & 0.13218 & 83.0\% \\
\bottomrule\end{tabular*}\par\end{table}

With the same scorer and 22 batched predictor calls, group updates increased mean PESQ by 0.435 relative to end-of-sweep updates (paired 95\% bootstrap interval [0.392, 0.478]). PESQ increased on 125 of 128 clips. With 11 calls, a single grouped sweep also outperformed independent selection (2.518 vs.\ 2.287). Runtime, memory use and floating-point cost can vary at the same call count. At 22 calls, both schedules edit nearly the same fraction of frames despite the gap in PESQ. A second grouped pass adds 0.053 [0.030, 0.080]. Repeating synchronous selection degrades performance even relative to a single independent pass.

\subsection{What does the calibration head use?}
We retrain the head with two factors varied independently. Removing the candidate block zeros all 125 candidate and quantizer features while retaining the 121 spectral features. Native-only training uses labels from unedited backgrounds. We keep the number of sampled positions per step and optimizer schedule fixed and select checkpoints on all development backgrounds.
\begin{table}[H]\small
\tabhead{Factorial ablation on DAC. Mixed training uses three backgrounds per position, so it also provides more labels per step.}{tab:ab}
\centering
\begin{tabular*}{.96\linewidth}{@{\extracolsep{\fill}}llrrr@{}}
\toprule
Candidate features & Backgrounds & PESQ $\uparrow$ & Mel $\downarrow$ & Edited\\
\midrule
No & Native & 2.531 & 0.13288 & 84.8\% \\
No & Mixed & 2.528 & 0.13284 & 83.8\% \\
Yes & Native & 2.567 & 0.13217 & 83.3\% \\
Yes & Mixed & 2.571 & 0.13218 & 83.0\% \\
\bottomrule\end{tabular*}\par\end{table}
With the head present and backgrounds mixed, restoring all 125 candidate and quantizer features added 0.043 PESQ [0.023, 0.063]. With the block present, adding edited training backgrounds changed PESQ by 0.004 [$-0.017$, 0.024]. This interval includes zero.
\subsection{Encoding cost}
On DAC the predictor and calibration head add 517,408 and 28,417 parameters respectively (545,825 total). On one NVIDIA A40, median waveform-to-index times were 27.13 ms (native), 29.97 ms (beam), 42.70 ms (proxy) and 55.60 ms (calibrated) per DAC clip. We synchronized CUDA, randomized method order and measured 60 clips at batch size one after eight warm-ups. Input resided on the GPU. We timed offline encoding, excluding I/O, playback decoding and buffering. The backward sweep requires future frames.
\keepsection\section{Conclusion}
On three-stage DAC, immediate group updates raised mean wideband PESQ by 0.435 over synchronous updates with the same number of predictor calls. Calibrated search exceeded native RVQ in mean PESQ on all six codecs, although the paired interval included zero for MOSS. The benefit of calibration over the proxy alone varied by codec. This study covers short speech clips and one rate per codec. It leaves listener preference, other rates and streaming operation open.

\keepsection\appendix
\titleformat{\section}{\Large\sffamily\bfseries\color{ink}}{\textcolor{tealx}{Appendix~\thesection.}}{.65em}{}
\section{Implementation and Evaluation Details}\label{app:details}
\small

\lead{Spectral conventions.}All transforms use the codec sampling rate, a centered 1,024-point STFT with a Hann window and reflection padding, 80 Slaney-normalized Mel bands up to 8 kHz and $\log(1+100u)$ for Mel magnitude $u$. The real-decoder objective in Eq.~\eqref{eq:ref}, the training gains in Eq.~(5) and reported Mel MAE use a 256-sample hop and retain all frames, including the last. Predictor targets and source blocks in Eq.~(2) use the aligned hops in Table~\ref{tab:hops}. We discard the final STFT frame, then group consecutive spectra without overlap. Multiplication by $T$ in Eq.~(5) matches the approximate scale of the proxy sum. The time grids can differ.

\par\noindent\begin{minipage}{\linewidth}\small
\tabhead{Sampling rates and alignment of predictor targets. Hops are in samples.}{tab:hops}
\centering
\begin{tabular*}{\linewidth}{@{\extracolsep{\fill}}lrrrr@{}}
\toprule
Codec & Rate (Hz) & Samples/frame & Proxy hop & Spectra/block\\
\midrule
DAC & 44,100 & 512 & 256 & 2\\
EnCodec & 24,000 & 320 & 160 & 2\\
SpeechTokenizer, X-Codec & 16,000 & 320 & 160 & 2\\
Mimi, MOSS & 24,000 & 1,920 & 240 & 8\\
\bottomrule
\end{tabular*}
\end{minipage}\par

\lead{Calibration labels.}For DAC, draw one uniform offset in $\{0,\ldots,23\}$ per clip and sample every 24th frame from that offset, dropping out-of-range positions. This yields 551 positions from 76 development clips. For each other codec, sample five frame indices per clip without replacement (380 positions). The scale $\sigma$ is the sample standard deviation over all training positions, included backgrounds and ten candidates, including zeros.
 
For partial edits we use a proposal network fitted separately to each codec on the training split to predict a descent direction $p_t$ from gradients of log-Mel MAE through the frozen decoder at native codes. For each nonnative displacement $v_{t,k}=z_t(k)-z_t(0)$ we score $p_t^\top v_{t,k}/\max(\|v_{t,k}\|^2,10^{-12})$. Rank frames by the best alternative score and replace the top $\operatorname{round}(T/4)$ with their winning alternatives. The dense DAC state comes from one forward grouped pass of the uncalibrated predictor. These label-generation steps are offline.

\lead{Representations.}DAC uses 24 coordinates spanning the three eight-dimensional output projections after subtracting a fixed offset. MOSS uses a corresponding 24-dimensional representation with its global projection. Both retrieve codes by normalized direction in the stage space. EnCodec uses 128 coordinates. SpeechTokenizer (HuBERT average) and X-Codec (HuBERT LibriSpeech) use 1,024. Mimi sums semantic and acoustic projections in 512 dimensions. The head uses stage and neighbor rank, query and code norms, cosine similarities, changes relative to the native path, residual magnitudes and displacement alignment. DAC also includes normalized query--code differences and projected residual coordinates. Its head has $121+24+24+1+76=246$ inputs. Elsewhere the input count is $81+2d+1+34$ for representation width $d$.

\lead{Optimization.}For predictor training, we replace each frame independently with probability 0.25 using a uniform nonnative tuple. We average the predictor's spectral MAE on both sequences and add MAE for the change in spectrum (weight 0.5) and the change in block error against the source (0.6). AdamW uses 6,500 steps, batch 24 and a one-cycle schedule peaking at 0.0018. Calibration uses 16,390 training positions on DAC and 15,360 elsewhere. We standardize inputs, clip at six standard deviations and use SiLU with 0.1 dropout after the first activation. We train 600 steps at batch 64, then up to 1,200 at batch 8 with peak learning rates 0.0016 and 0.00035. Development loss selects checkpoints including the warm start.

\lead{Measurement.}Each frame carries 30 bits (33 for Mimi), excluding containers. We measure wideband PESQ \cite{pesq}, STOI \cite{stoi}, ESTOI \cite{estoi} and log-spectral distance at 16 kHz. LSD averages per-frame RMS differences in dB with a floor 80 dB below the reference peak. SI-SDR \cite{sisdr} uses the codec rate without delay search, which can give negative scores. We average per-clip metrics for seeds 105--107 and take percentile intervals from 10,000 paired speaker bootstrap draws. Intervals capture speaker variability at fixed weights, without adjustment for multiple comparisons.

\lead{Use of AI Tools.}OpenAI Codex assisted with code implementation, statistical analysis, literature searches, and drafting the manuscript.

\Needspace{10\baselineskip}\begingroup
\renewcommand{\baselinestretch}{1}

\endgroup

\end{document}